# Generalized Nonlinear Coding and Memoryless Decoding for Spectral Shaping of PAM Signal in High-Speed IM/DD Transmission

**Xiaobo Zeng[1, *], Yue Li[1], Siwei Chen[1], and Ruonan Deng[2]**

*[1]Hunan Province Key Laboratory of Credible Intelligent Navigation and Positioning, Key Laboratory of Intelligent, Computing and Information Processing of Ministry of Education, National Center for Applied Mathematics in Hunan, Xiangtan University, Xiangtan, 411105, China.*

*[2]China Building Materials Inspection and Certification Group Hunan Co., Ltd., Changsha, 410036, China.*

**xiaobo.zeng@xtu.edu.cn*

**Abstract:** A spectral-shaping-scheme based on generalized-nonlinear-coding and memoryless-decoding is proposed and demonstrated. 68.4 GBaud-OOK, 53.8 GBaud-PAM-4 and 44.2 GBaud-PAM-8 signals can be effectively transmitted in a 2-km IM/DD system with 17.5 GHz brick-wall-bandwidth limitation, achieving the FTN-ratios of 26.3%, 53.7% and 95.4%, respectively.

## 1. Introduction

The rapid growth of data-center traffic, driven by the increasing adoption of cloud services and mobile-broadband applications, has created a strong demand for higher-capacity Ethernet links implemented in a cost-effective manner. Accordingly, high-performance short-reach optical transmission based on intensity modulation and direct detection (IM/DD) has attracted considerable research interest [1-3]. To deliver greater capacity within a limited bandwidth, various partial-response (PR) coding and spectral-shaping techniques have been proposed to reshape the signal spectrum and improve tolerance to bandwidth constraints. In these techniques, the zeros or poles of the transfer function are optimized to tailor the PR characteristics of polynary shaping, Tomlinson–Harashima precoding (THP) and nonlinear differential coding, respectively [4, 5]. However, encoding generally increases the number of signal amplitude levels, which reduces the noise margin; consequently, a tradeoff exists among the degree of spectral shaping, noise tolerance, and computational complexity.

In this paper, we propose a spectral-shaping scheme based on generalized nonlinear coding (GNLC) and memoryless decoding, in which the zeros and poles are jointly adjusted to shape the spectrum of pulse-amplitude-modulated (PAM) signals and enhance their tolerance to bandwidth limitations. The effectiveness of the proposed method is evaluated. Under a 17.5-GHz brick-wall bandwidth constraint, 68.4-GBd on-off keying (OOK), 53.8-GBd PAM-4, and 44.2-GBd PAM-8 signals can be effectively transmitted over a 2-km IM/DD link, achieving corresponding faster-than-Nyquist (FTN) ratios of 26.3%, 53.7%, and 95.4%, respectively.

## 2. Principle

The block diagrams of the proposed encoder and memoryless decoder are illustrated in Fig. 1(a). For an $m$-level pulse-amplitude-modulation (PAM-$m$) input sequence, the generalized nonlinear coding (GNLC) operation and the corresponding memoryless decoding are formulated as:

$$k_n = \lfloor \alpha \cdot y_{n-1} + \beta \cdot \tilde{x}_{n-1} \rfloor, (1)$$

$$\tilde{x}_n = \text{mod}(x_n - k_n, m), (2)$$

$$y_n = \tilde{x}_n + k_n, (3)$$

$$x_n = \text{mod}(y_n, m), (4)$$

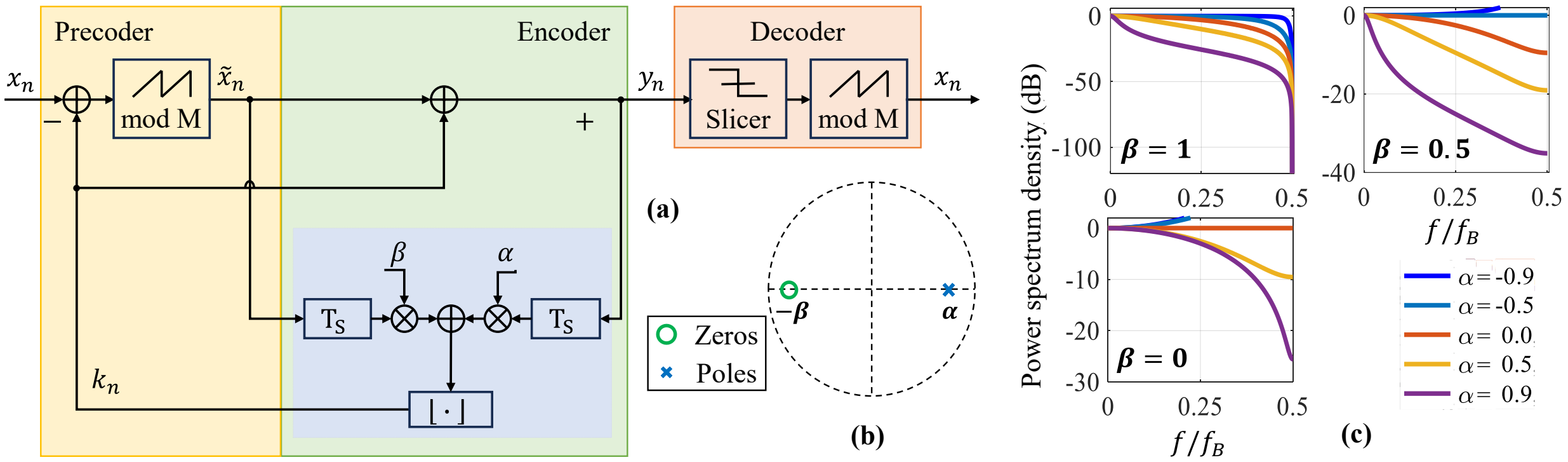

Fig. 1. (a) Block diagrams of the encoder combined with precoder for the generalized nonlinear coding and the memoryless decoding. (b) Zeros and poles of the linearized transfer function of GNLC. (c) Power spectrum density of the encoded symbols $y_n$ for different parameters of $\alpha$ and $\beta$.

where $k_n$ is differential kernel, which combines the previous encoded symbol $y_{n-1}$ and the previous precoded symbol $\tilde{x}_{n-1}$ through the coefficients $\alpha$ and $\beta$, respectively, thereby enabling flexible spectral shaping for PAM signaling. The $x_n$ denotes an original PAM symbol, $x_n \in \{0, 1, \ldots, m-1\}$. $\tilde{x}_n$ denotes a pre-coded symbol, $\tilde{x}_n \in \{0, 1, \ldots, m-1\}$, and $y_n$ denotes an encoded output symbol, $y_n \in \{0, 1, \ldots, M-1\}$. The $m$ and $M$ represent the numbers of amplitude levels of the input original PAM symbol and the encoded symbol, respectively. The operators $\lfloor \cdot \rfloor$ and $\mathrm{mod}(\cdot)$ denote the floor and modulo operations, respectively, which are the nonlinear function. Eq. (1)-(4) correspond to the kernel computation, precoding, encoding, and memoryless decoding, respectively. The kernel-assisted precoding implemented through Eqs. (1) and (2) prevents the successive symbol errors and error propagation during the decoding step. Furthermore, Eq. (1)-(3) can be compactly merged into the simple equation shown in Eq. (5).

$$y_n = \begin{cases} x_n + Q_n \cdot m, & \text{for } x_n \geq R_n \\ x_n + (Q_n + 1) \cdot m, & \text{for } x_n < R_n \end{cases}, \text{ where } Q_n = \lfloor k_n/m \rfloor, R_n = \mathrm{mod}(k_n, m) \tag{5}$$

The number of levels of the encoded symbol $y_n$ depends on $m$, $\alpha$ and $\beta$. For example, when $m$=2, $\alpha$=0.5 and $\beta$=1, one obtains $M$=4, and the corresponding normalized transition-weight vector is $w = 1/6 \cdot (1, 2, 2, 1)^T$. When $m$=4, $\alpha$=0.5 and $\beta$=1, then $M$=12, and the transition matrix is $w = 1/144 \cdot (1, 4, 9, 15, 20, 23, 23, 20, 15, 9, 4, 1)^T$. When $m$=8, $\alpha$=0.5 and $\beta$=1, then $M$=28, and the transition matrix is $w = 1/10368 \cdot (1, 8, 27, 63, 117, 189, 278, 379, 485, 586, 675, 747, 800, 829, 829, 800, 747, 675, 586, 485, 379, 278, 189, 117, 63, 27, 8, 1)^T$. Based on Eq. (1)-(3), the equivalent linearized transfer function and the power spectral density (PSD) of the GNLC output can be expressed as

$$H(z) = \frac{1+\beta z^{-1}}{1-\alpha z^{-1}} = \frac{z+\beta}{z-\alpha} \tag{6}$$

$$S(\omega) = \frac{(1-\alpha)^2}{(1+\beta)^2} \cdot \frac{1+\beta^2+2\beta\cos(\omega T)}{1+\alpha^2-2\alpha\cos(\omega T)} \tag{7}$$

where $T$ is the symbol duration time. The zero at -$\beta$ and the pole at $\alpha$ of the linearized transfer function are illustrated in Fig. 1(b), where $|\alpha| < 1$ ensures a stable pole inside the unit circle. As indicated by Eq. (7), the spectral profile of the GNLC signal is governed by $\alpha$ and $\beta$, enabling flexible control of the occupied bandwidth. Fig. 1(c) shows the power spectrum density of the encoded symbols $y_n$ for different parameters of $(\alpha, \beta)$. For clarity, this paper only considers only the single-tap case with one $(\alpha, \beta)$ pair. Nevertheless, the proposed scheme can be extended to a multi-tap GNLC structure using coefficient vectors of $([\alpha_1, \alpha_2, \ldots, \alpha_{N_\alpha}], [\beta_1, \beta_2, \ldots, \beta_{N_\beta}])$, where $N_\alpha$ and $N_\beta$ denote the numbers of $\alpha$-taps and $\beta$-taps, respectively.

## 3. Simulation Setup and Results Analysis

The simulation setup, illustrated in Fig. 2(a), emulates an externally modulated IMDD link operating in theC-band, with 2-km of standard single-mode fiber (SSMF). The aggregate electrical response of the transmitter is modeled as a brick-wall low-pass filter with a bandwidth of 17.5 GHz, as shown in Fig. 2(e). Both the digital-to-analog converter (DAC) and analog-to-digital converter (ADC) are represented as finite-resolution quantizers with an effective number of bits (ENOB) of 6 [6]. Furthermore, the dark current, responsivity and the power spectral density of thermal noise of the photodiode (PD) are set as $5 \times 10^{-9}$A, 0.8 A/W, and $10 \times 10^{-12}$ $\mathrm{A/Hz}^{1/2}$, respectively. In addition, to quantify the bandwidth-compression level, the faster-than-Nyquist (FTN) ratio is defined as

$$FTN\ ratio = (B_S - 2B_{DAC})/2B_{DAC} = B_S/2B_{DAC} - 1 \tag{8}$$

where $B_S$ denotes the symbol rate, and $B_{DAC} = 17.5$ GHz is the available electrical bandwidth.

For the DSPs at the transmitter (Tx-DSP), as depicted in Fig. 2(b), the generated random bit sequence is mapped into the symbols with the format of PAM-8 and with the length of $2^{16}$. The GNL coding module is then applied to introduce controlled inter-symbol correlations. The up-sampling with 6 samples-per-symbol (sps) and a root-raised-cosine filter (RRC) based pulse shaping with a roll-off factor of 0.01 are used. A 40 Gbaud signal is generated with the bandwidth of 40.4 GHz. After optimized clipping and quantization, the digital waveform is fed to the DAC. The resulting analog signal is filtered by the brick-wall electrical filter, and then modulated onto the 1550 nm optical carrier by a Mach-Zehnder modulator (MZM) with a half-wave voltage of $V_\pi$= 4 V. The nominal linewidth and relative intensity noise (RIN) factor of the optical carrier are 1 MHz. and -150 dBc/Hz, respectively.

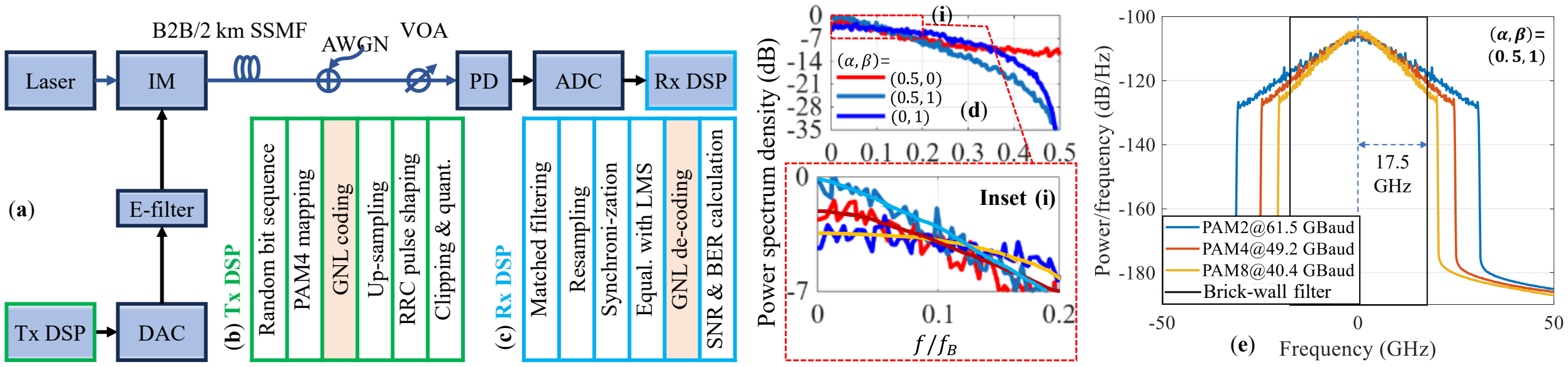

Fig. 2. (a) Simulation setup with the (b) Tx DSP and (c) Rx DSP. (d) Power spectrum density of the encoded symbol $y_n$ for different parameters of $(\alpha, \beta)$ and the zoom-up inset. (e) Spectra of signal with $(\alpha, \beta) = (0.5, 1)$ before and after the brick-wall filter of DAC with 17.5 GHz for PAM2, PAM4 and PAM8 with 61.5 GBaud, 49.2 GBaud and 40.4 GBaud, respectively.

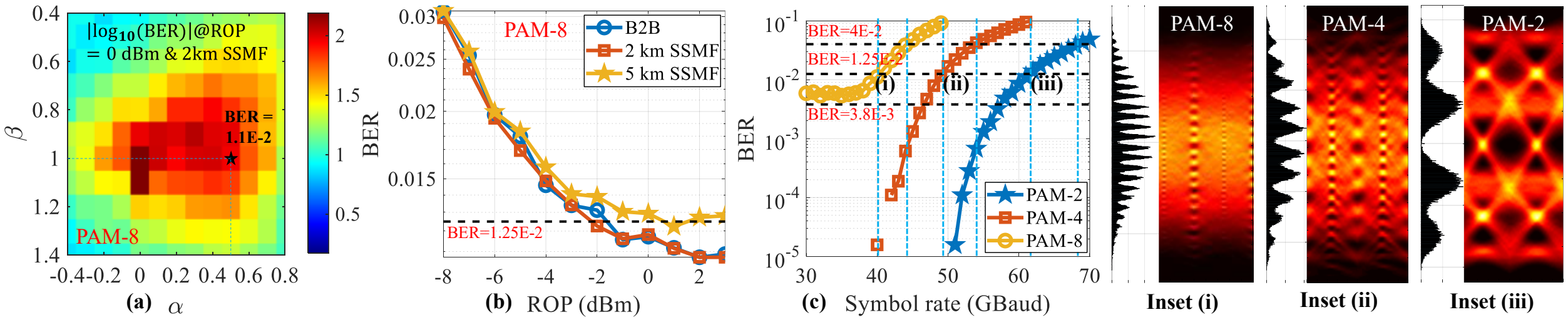

Fig. 3. (a) Recovered BER of PAM8 signal versus the 1-tap pair of (α, β). (b) Recovered BER of PAM8 signal versus the received optical power of PD for the situations of back-to-back, 2 km SSMF and 5 km SSMF, respectively. (c) Recovered BERs of PAM2, PAM4 and PAM8 signals versus the symbol rates with the insets of eye-diagrams at the BER threshold of 1.25E-2, respectively.

At the receiver side, a variable optical attenuator (VOA) is used to adjust the received optical power (ROP) of the target signal. Then the signal is detected by a photodiode (PD). For the DSP chain at receiver (Rx-DSP), as shown in Fig. 2(d), the matched filtering, resampling to 2-sps, frame synchronization, $T_s/2$-spaced least-mean-square (LMS)-based equalization, and modulo function-based GNL decoding are used. Finally, the SNR and BER are computed to evaluate the system performance. Fig. 3(a) shows the BER of the recovered PAM-8 signal as a function of the 1-tap coefficient pair $(\alpha, \beta)$. It was measured at an ROP of 0 dBm after 2 km of SSMF transmission. The BER depends strongly on the choice of $(\alpha, \beta)$. There is a trade-off between the degree of spectrum shaping, and the number of amplitude levels or noise tolerance. In this paper, we focused on evaluating the system performance at $(\alpha, \beta)$=(1,0.5). Fig. 3(b) illustrates the BER of the 40 GBaud PAM-8 signal against the ROP for back-to-back (B2B), 2 km SSMF and 5 km SSMF. For 5 km transmission, a small power penalty and an error floor near the threshold appear, which mainly caused by the interplay between chromatic dispersion-induced power fading and square-law detection. Even so, the BER stays close to the threshold. Fig. 3(c) compares the BER of PAM-2, PAM-4 and PAM-8 as the symbol rate rises from 30 to 70 GBaud. The BER of every format rises as the symbol rate increases, mainly because the system bandwidth is limited, as shown in Fig. 2(e). Higher-order formats are more sensitive because their decision levels are packed more closely. At the BER threshold of $1.25 \times 10^{-2}$, the highest symbol rates reached by PAM-8, PAM-4 and PAM-2 are about 40.4, 49.2 and 61.5 GBaud, respectively. These correspond to the line rates of about 121.2, 98.4 and 61.5 Gb/s. The corresponded FTN ratios are 15.4%, 40.6% and 75.7%, respectively. The eye-diagrams are shown in inset (i), (ii) and (iii). When BER threshold of $4 \times 10^{-2}$ is relaxed, the symbol rates of 44.2, 53.8, and 68.4 GBaud can be reached by PAM-8, PAM-4 and PAM-2, respectively. The corresponded FTN ratios are 26.3%, 53.7% and 95.4%, respectively.

## 4. Conclusions

This paper proposes a generalized nonlinear coding spectral shaping scheme and the corresponding memoryless decoding method for high-speed IM/DD transmission. The derivation of the transfer function and the power spectrum density of GNLC are given. The zeros and poles are jointly adjusting to shape the pulse amplitude modulation (PAM) signal spectrum and enhance the tolerance to bandwidth limitations. Numerical results validate the effectiveness of the proposed method. Under the 17.5 GHz brick-wall bandwidth, 68.4 GBaud OOK, 53.8 GBaud PAM-4 and 44.2 GBaud PAM-8 can be effectively transmitted in 2-km IM/DD system.

## 5. Acknowledgements

This work was supported in part by the Key Research and Development Program of Hunan Province (2026QK3038), in part by the Natural Science Foundation of Hunan Province (2026JJ60507), in part by the Scientific Research Fund of Hunan Provincial Education Department (25C0062), in part by the Doctoral Research Startup Foundation of Xiangtan University (24QDZ32), and in part by the Hunan Training Program of Innovation and Entrepreneurship for Undergraduates (S202510530288, S202510530298, S202610530332, S202610530292).